\documentclass[final,3p,times,twocolumn]{elsarticle}

\usepackage{graphicx}
\usepackage{subcaption}
\usepackage{amsmath,amssymb}
\usepackage{booktabs}
\usepackage{tabularx}
\usepackage{placeins}
\usepackage{balance}
\usepackage{xcolor}
\usepackage{url}
\usepackage[
  colorlinks=true,
  linkcolor=blue,
  anchorcolor=blue,
  citecolor=blue,
  urlcolor=blue
]{hyperref}

\graphicspath{{figures/}}
\DeclareGraphicsExtensions{.pdf}
\newcommand{\pairedpanelwidth}{0.48\textwidth}
\newcommand{\stackplots}[2]{%
  \vbox{\offinterlineskip
    \hbox{\includegraphics[width=\linewidth]{#1}}%
    \hbox{\includegraphics[width=\linewidth]{#2}}%
  }%
}
\biboptions{sort&compress}
\makeatletter
\def\ps@pprintTitle{%
  \def\@oddhead{\hfil\normalfont\small\itshape Submitted to Chinese Physics C\hfil}%
  \let\@evenhead\@oddhead
  \let\@oddfoot\@empty
  \let\@evenfoot\@empty}
\makeatother

\newcommand{\pcformula}[1]{\ensuremath{#1}}
\newcommand{\pcformulaTwoLine}[1]{%
  \raisebox{-0.45\baselineskip}{\pcformula{#1}}}
\newcommand{\pcformulaThreeLine}[1]{%
  \raisebox{-0.90\baselineskip}{\pcformula{#1}}}

\begin{document}

\begin{frontmatter}

\title{\boldmath Semi-Supervised Learning for Photon--Proton Discrimination at LHAASO-KM2A}

\author[a,b]{Chao Yang\fnref{equal}}
\author[a,b]{Yongfeng Zhu\fnref{equal}}
\author[a,b]{Manlin Chang}
\author[a,c]{Hongkui Lv}
\author[a,c]{Xiaopeng Zhang}
\author[a,c]{Yunxiang Bai}
\author[a]{Songzhan~Chen}
\author[a,b]{Manqi~Ruan\corref{cor1}}
\fntext[equal]{These authors contributed equally to this work.}
\cortext[cor1]{Corresponding author. Email: \texttt{ruanmq@ihep.ac.cn}}

\address[a]{Institute of High Energy Physics, Chinese Academy of Sciences, 19B Yuquan Road, Shijingshan District, Beijing 100049, China}
\address[b]{University of Chinese Academy of Sciences, 19B Yuquan Road, Shijingshan District, Beijing 100049, China}
\address[c]{TIANFU Cosmic Ray Research Center, Chengdu 610213, China}

\begin{abstract}
Suppressing the overwhelming cosmic-ray background is essential for ground-based high-energy gamma-ray astronomy. We present a semi-supervised photon--proton discrimination framework for the Kilometer Square Array (KM2A) of LHAASO that couples a physics-informed dual-stream graph neural network with Momentum Contrast (MoCo) self-supervised pretraining. Built on ParticleNet, the encoder processes hit-level spatial, charge, and timing measurements from electromagnetic particle detectors (EDs) and muon detectors (MDs) in dedicated branches before fusing cross-detector features in a shared dynamic graph. After contrastive pretraining on approximately $14.9\times 10^6$ unlabeled simulated air showers, the network is fine-tuned end-to-end on labeled photon and proton events. Across a systematic label-scaling benchmark against the identical architecture trained from scratch, pretraining substantially improves discrimination when labeled data are scarce, reducing the labeled sample required to reach a given performance by roughly an order of magnitude in the low-label regime while converging to the fully supervised baseline once labels are abundant ($\gtrsim 10^4$ events per class). At the full training scale of $10^6$ events per class, the classifier achieves an ROC area under the curve of $0.984$ and a global quality factor of $Q = 11.10$ on an independent test sample, consistently outperforming the traditional muon-to-electromagnetic response ratio across energy and zenith angle—improving $Q$ by $44\%$ at $63.1$--$100~\mathrm{TeV}$ and by $105\%$ at $45^\circ$--$50^\circ$. Representation analysis further shows that, even without class labels, pretraining learns key shower properties—shower size, muon content, hit timing, and lateral structure—that directly support photon--proton discrimination.
\end{abstract}

\begin{keyword}
LHAASO \sep KM2A \sep photon--proton discrimination \sep deep learning \sep semi-supervised learning \sep ParticleNet \sep Momentum Contrast \sep label efficiency
\end{keyword}

\end{frontmatter}

\section{Introduction}

Very-high-energy and ultra-high-energy gamma-ray observations provide a direct window into the non-thermal Universe, probing extreme particle acceleration and cosmic-ray transport in astrophysical environments. Unlike charged cosmic rays, which are deflected by Galactic and extragalactic magnetic fields, neutral gamma rays travel along straight trajectories and point back to the sites where relativistic particles interact with ambient gas, radiation, or magnetic fields. In the TeV--PeV regime, sensitive sky surveys have opened the systematic study of Galactic PeVatrons and cosmic-ray origins \cite{Cao2021LHAASOPeVatron,LHAASOCatalog2024}.

At energies above a few TeV, rapid flux decline renders space-borne detectors statistics-limited, shifting observations to ground-based arrays that sample secondary particles in extensive air showers. The Large High Altitude Air Shower Observatory (LHAASO)~\cite{Ma2022LHAASOInstruments}, situated at $4410~\mathrm{m}$ altitude in Daocheng, Sichuan, combines a large effective area with a wide field of view and near-continuous duty cycle to survey the northern gamma-ray sky from sub-TeV to PeV energies \cite{Cao2021LHAASOPeVatron,LHAASOCatalog2024}.

\begin{figure}[t]
  \centering
  \includegraphics[width=0.92\linewidth]{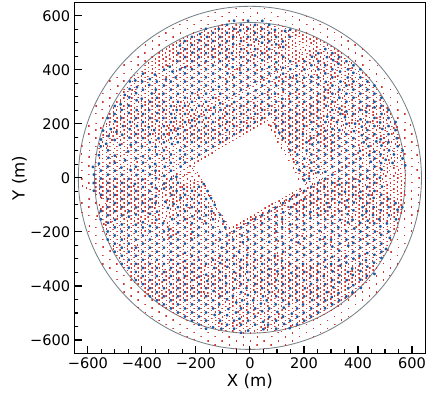}
  \caption{Layout of the LHAASO-KM2A array in the detector simulation. Red squares mark the 5216 electromagnetic particle detectors (EDs) and blue circles the 1188 muon detectors (MDs).}
  \label{fig:km2a-layout}
\end{figure}

The Kilometer Square Array (KM2A), the largest sub-array of LHAASO, comprises 5216 electromagnetic particle detectors (EDs) and 1188 buried water Cherenkov muon detectors (MDs) interleaved over an area exceeding $1~\mathrm{km}^2$, as illustrated in Fig.~\ref{fig:km2a-layout} \cite{LHAASODataQuality2025}. Whereas the surface EDs sample the abundant electrons, positrons, and secondary photons in the shower front, the soil-shielded MDs measure the penetrating muonic component. A central challenge in KM2A gamma-ray analyses is rejecting the isotropic background of cosmic-ray protons and heavier nuclei, which outnumber primary gamma rays by several orders of magnitude. Because purely electromagnetic cascades generate far fewer muons than hadronic cascades of comparable energy \cite{LHAASODataQuality2025,ZHANG2017429,Zuo2015KM2AMD,LHAASO:2024rtc}, conventional KM2A analyses select photon candidates using the ratio of reconstructed muon to electromagnetic responses \cite{LHAASO2021CrabPerformance,Cao2024MuonContent}. Although physically transparent and robust, compressing an entire air shower into two integrated counts discards fine-grained information carried by lateral hit topologies, local charge fluctuations, and shower-front arrival-time residuals.

Deep learning methods overcome this limitation by operating directly on hit-level or station-level measurements, and neural classifiers—including convolutional and graph neural networks (GNNs)—have demonstrated clear gains in background rejection for LHAASO-KM2A, HAWC, and related air-shower experiments \cite{6c0e19a12e2d426a8e6a9f42be01c2ea,Alfaro2022HAWC,Alfaro2025HAWCML,Li2025MLBackgroundRejection,Huang2025KM2AParticleNetLite}. Because the triggered stations in an air shower form a variable-length, irregular point cloud with spatial coordinates, signal amplitudes, and hit times, dynamic graph architectures such as ParticleNet \cite{Qu:2019gqs}, built upon EdgeConv layers \cite{2018arXiv180107829W}, are naturally suited to KM2A events.

Standard supervised training of deep point-cloud networks nevertheless relies on large, fully labeled Monte Carlo (MC) datasets. Generating high-statistics CORSIKA and Geant4 air-shower libraries is computationally demanding—particularly at high energies—whereas air-shower arrays continuously record vast quantities of unlabeled events. Moreover, representations pretrained without truth labels offer a promising route toward learning directly from unlabeled experimental triggers before calibrating decision boundaries on labeled subsets. Motivated by these considerations, we develop a semi-supervised photon--proton discrimination framework for LHAASO-KM2A that combines a dual-stream ParticleNet encoder with Momentum Contrast (MoCo) self-supervised pretraining \cite{He2020MoCo}. Because ED and MD hits play distinct physical roles, our architecture extracts intra-detector features in separate EdgeConv streams before fusing them in a shared feature-space graph \cite{Jin2020FusedGNN}. We evaluate how contrastive pretraining on unlabeled showers improves downstream label efficiency relative to training the identical architecture from random initialization, benchmark full-sample discrimination against the traditional KM2A response ratio, and examine the physical structure of the learned representation prior to supervised fine-tuning.

The remainder of this paper is organized as follows. Section~\ref{sec:methods} describes the simulated datasets, hit-level inputs, dual-stream network architecture, data augmentation, and MoCo pretraining and fine-tuning procedures. Section~\ref{sec:scaling} presents the label-scaling comparison between semi-supervised fine-tuning and training from scratch. Section~\ref{sec:performance} evaluates full-sample discrimination performance, including score distributions, receiver operating characteristic (ROC) curves, and dependence on reconstructed energy and zenith angle. Section~\ref{sec:representation} investigates the physical organization of the pretrained representation via principal component analysis and symbolic regression. Section~\ref{sec:conclusions} summarizes our conclusions and outlines future applications to LHAASO observational data.

\section{Data and Discrimination Methods}
\label{sec:methods}

\subsection{Simulated Samples and Hit Representation}

This study is based on Monte Carlo air-shower simulations of primary gamma rays and protons. Atmospheric cascade development is simulated with CORSIKA \cite{Heck1998CORSIKA}, and the KM2A detector and electronics responses are modeled with the Geant4-based package G4KM2A \cite{LHAASO:2024rtc}. Both species are subjected to identical reconstruction and data-quality criteria representative of standard KM2A analyses, requiring well-reconstructed shower cores inside the fiducial array, reconstructed zenith angles $\theta_{\rm rec} \lesssim 50^\circ$, and reconstructed energies spanning $10^{0.5}$--$10^4~\mathrm{TeV}$. Full event-selection cuts are listed in \ref{app:sample-inputs}.

For each selected event, triggered hits with recorded signal amplitude $\mathrm{PE} > 1$ are separated into ED and MD streams and ranked by decreasing amplitude, retaining up to 280 ED hits and 176 MD hits as network inputs. Prior to feature normalization, each retained hit $i$ in either stream is described by a six-dimensional feature vector,
\begin{equation}
  \begin{aligned}
    \boldsymbol{f}_i &=
      (u_i, v_i, w_i, r_i, \log_{10}\mathrm{PE}_i, t_i),\\
    r_i &= \sqrt{u_i^2 + v_i^2 + w_i^2}.
  \end{aligned}
  \label{eq:hit-features}
\end{equation}
Here $(u_i, v_i)$ are the coordinates of the hit projected onto the plane perpendicular to the reconstructed shower axis, centered on the reconstructed shower core, and $t_i$ is the raw hit arrival time (in nanoseconds) within the event readout window. Rather than representing detector elevation, $w_i$ encodes the signed arrival-time residual relative to the reconstructed planar shower front, converted to length units via
\begin{equation}
  \begin{aligned}
    w_i &= c\left[t_i - t_{\mathrm{plane}}(\boldsymbol{x}_i)\right],\\
    c &= 0.2998~\mathrm{m/ns},
  \end{aligned}
  \label{eq:front-time-residual}
\end{equation}
where $t_{\mathrm{plane}}(\boldsymbol{x}_i)$ is the expected arrival time of a planar front at detector position $\boldsymbol{x}_i$ determined from the reconstructed shower direction and core time offset \cite{LHAASO2021CrabPerformance}. Positive (negative) values of $w_i$ correspond to particles lagging behind (arriving ahead of) the reference plane, capturing shower-front curvature and thickness; consequently, $r_i$ measures a combined spatiotemporal distance from the shower core. The signal amplitude $\mathrm{PE}_i$, which incorporates the photomultiplier and readout electronics response, enters logarithmically as $\log_{10}\mathrm{PE}_i$ to compress its wide dynamic range, while detector identity (ED versus MD) is encoded implicitly by stream assignment. Identical hit preprocessing and feature affine normalizations (summarized in Table~\ref{tab:normalization}) are applied across pretraining and supervised training.

\subsection{Traditional Baseline}

As a physics benchmark, we implement the conventional KM2A hadron-rejection observable based on the ratio of reconstructed muon to electromagnetic particle numbers \cite{LHAASO2021CrabPerformance,Cao2024MuonContent}:
\begin{equation}
  R_{\mu/e} =
  \log_{10}\left(\frac{N_\mu + 10^{-4}}{N_e}\right),
  \label{eq:traditional-ratio}
\end{equation}
where $N_\mu$ sums the MD response within radial distances of $15$--$400~\mathrm{m}$ from the reconstructed shower core and $N_e$ sums the ED response within $200~\mathrm{m}$, both integrated over an arrival-time window of $[-30, 50]~\mathrm{ns}$ relative to the shower front. The $10^{-4}$ offset ensures a well-defined logarithm for muon-depleted photon showers with $N_\mu = 0$. Because photon-initiated showers are muon-poor, they populate the low-$R_{\mu/e}$ tail. To ensure an equitable comparison with the neural classifiers on our simulated dataset, selection cuts on $R_{\mu/e}$ are calibrated on the same validation sample and under the same optimization criteria as the network scores, rather than taken from fixed-cut source analyses.

\subsection{Dual-Stream ParticleNet Architecture}

\begin{figure*}[t]
  \centering
  \begin{subfigure}[t]{\pairedpanelwidth}
    \centering
    \includegraphics[width=\linewidth]{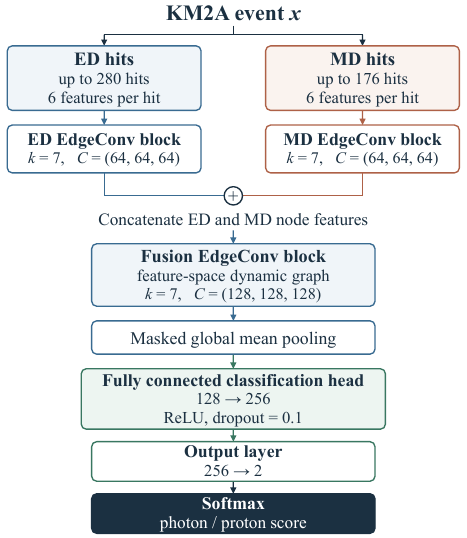}
    \caption{Dual-stream network architecture.}
    \label{fig:dualstream-encoder}
  \end{subfigure}
  \hfill
  \begin{subfigure}[t]{\pairedpanelwidth}
    \centering
    \includegraphics[width=\linewidth]{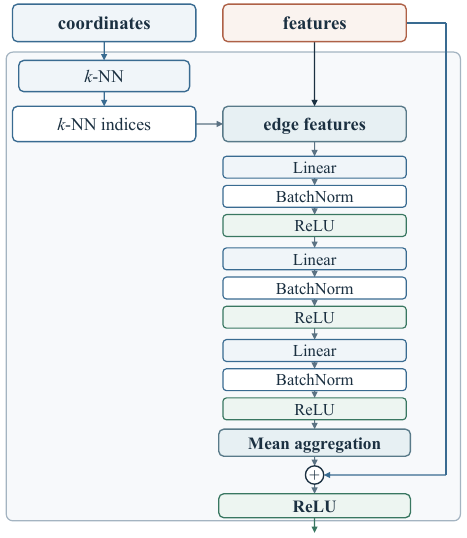}
    \caption{EdgeConv block.}
    \label{fig:edgeconv-block}
  \end{subfigure}
  \caption{Overview of (a) the dual-stream ParticleNet classifier and (b) its constituent EdgeConv block. ED and MD hit clouds are first processed in dedicated branches and then concatenated for cross-detector graph fusion and classification.}
  \label{fig:architecture}
\end{figure*}

While $R_{\mu/e}$ reduces an event to two aperture-integrated scalars, our neural classifier operates directly on the hit clouds of both sub-arrays using a dual-stream extension of ParticleNet \cite{Qu:2019gqs,2018arXiv180107829W,Jin2020FusedGNN}. At the core of ParticleNet is the EdgeConv block (Fig.~\ref{fig:edgeconv-block}), which dynamically builds a $k$-nearest-neighbor ($k$-NN) graph for each node, applies shared multilayer perceptrons (MLPs) with batch normalization and ReLU activations to pairwise edge features between a node and its neighbors, aggregates the resulting messages, and updates node embeddings through a residual connection. Stacking EdgeConv layers enables the network to capture multi-scale lateral shower morphology and local timing--charge correlations on irregular detector geometries.

Because the ED array exhibits dense hit patterns dominated by the electromagnetic shower front whereas MD hits are sparse and spatially separated, merging raw hits directly would force a single set of MLP layers to handle two disparate hit regimes at once while allowing dense ED neighborhoods to overwhelm sparse muon signals. As shown in Fig.~\ref{fig:dualstream-encoder}, we therefore route the ED and MD hit clouds through two parallel EdgeConv branches ($k=7$, channel widths $64, 64, 64$), allowing each stream to learn detector-specific local representations. The updated ED and MD node embeddings are then concatenated and passed into a shared fusion EdgeConv block ($k=7$, channel widths $128, 128, 128$) that constructs a dynamic graph in latent feature space to model cross-detector relationships between the electromagnetic footprint and muon hits. Masked global mean pooling over valid hits yields a 128-dimensional event representation, which feeds a fully connected classification head ($128 \rightarrow 256 \rightarrow 2$ with ReLU activation, dropout of $0.1$, and softmax output) to predict the photon score $p_\gamma$. Both semi-supervised fine-tuning and from-scratch supervised training employ this exact architecture.

\subsection{Data Augmentation}

Contrastive pretraining relies on generating two correlated views of each unlabeled shower—a weakly augmented view for the momentum key encoder and a strongly augmented view for the query encoder—that preserve underlying shower physics while perturbing detector-level realizations. In both views, we inject Gaussian noise into hit log-amplitudes and raw arrival times $t_i$, apply global similarity transformations (isotropic scaling, rotation, and axis reflections) to the transverse shower-plane coordinates $(u, v)$, and add independent per-hit transverse position jitter before recomputing $r_i$. Crucially, random hit masking is applied exclusively to the dense ED stream ($10\%$ drop probability in the weak view and $35\%$ in the strong view), leaving all MD hits intact so that scarce muon signals are never artificially erased into photon-like topologies. Detailed augmentation parameters are listed in Table~\ref{tab:pretraining-augmentation}.

\begin{figure*}[t]
  \centering
  \begin{subfigure}[t]{\pairedpanelwidth}
    \includegraphics[width=\linewidth]{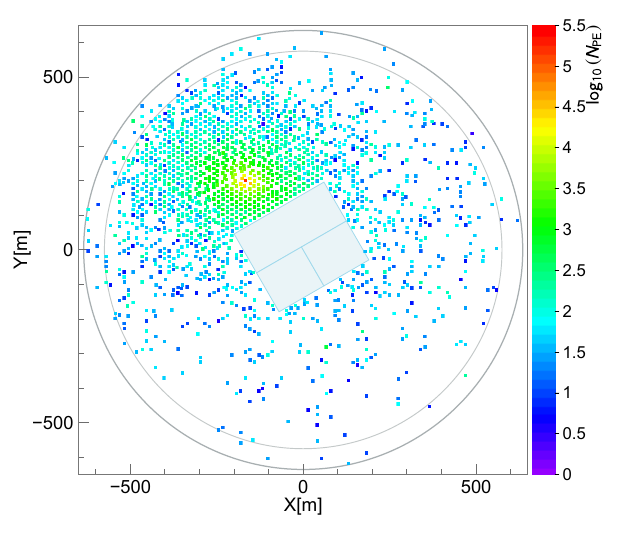}
    \caption{Original ED hits.}
  \end{subfigure}\hfill
  \begin{subfigure}[t]{\pairedpanelwidth}
    \includegraphics[width=\linewidth]{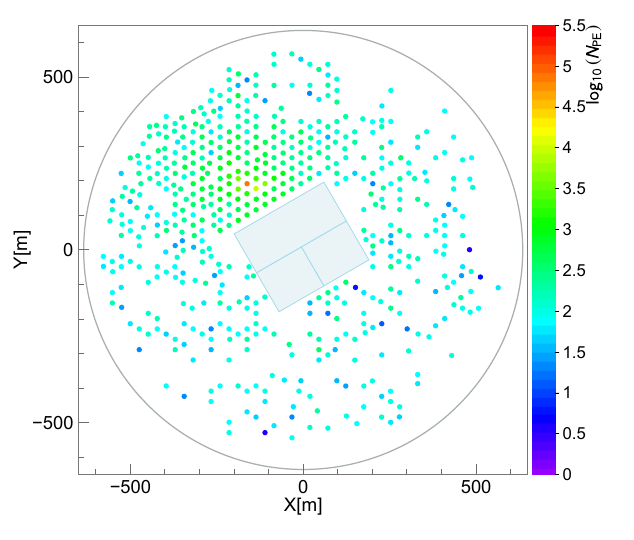}
    \caption{Original MD hits.}
  \end{subfigure}

  \smallskip
  \begin{subfigure}[t]{\pairedpanelwidth}
    \includegraphics[width=\linewidth]{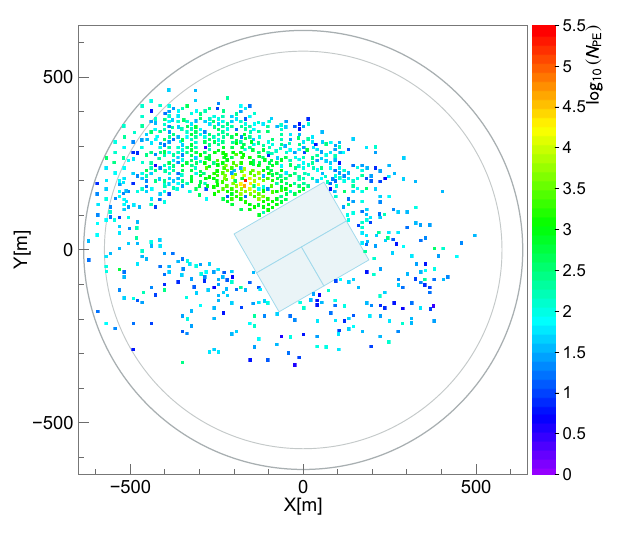}
    \caption{ED hits after weak augmentation.}
  \end{subfigure}\hfill
  \begin{subfigure}[t]{\pairedpanelwidth}
    \includegraphics[width=\linewidth]{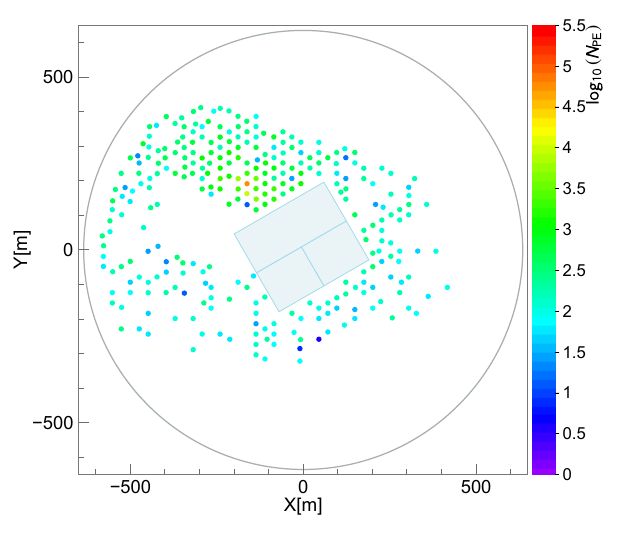}
    \caption{MD hits after weak augmentation.}
  \end{subfigure}
  \caption{Ground-plane maps of a simulated KM2A shower. The original view includes all hits above 1~PE, before the per-stream input limits are applied. For display, augmented hits within the array footprint are assigned to the nearest station of the same detector type. Color shows the summed signal per station on the same $\log_{10}(N_{\mathrm{PE}})$ scale in all four panels.}
  \label{fig:weak-augmentation}
\end{figure*}

Figure~\ref{fig:weak-augmentation} compares the ED and MD hit patterns of the same simulated shower before and after weak augmentation.

\subsection{Contrastive Pretraining and Supervised Fine-Tuning}

\begin{figure*}[t]
  \centering
  \includegraphics[width=\textwidth]{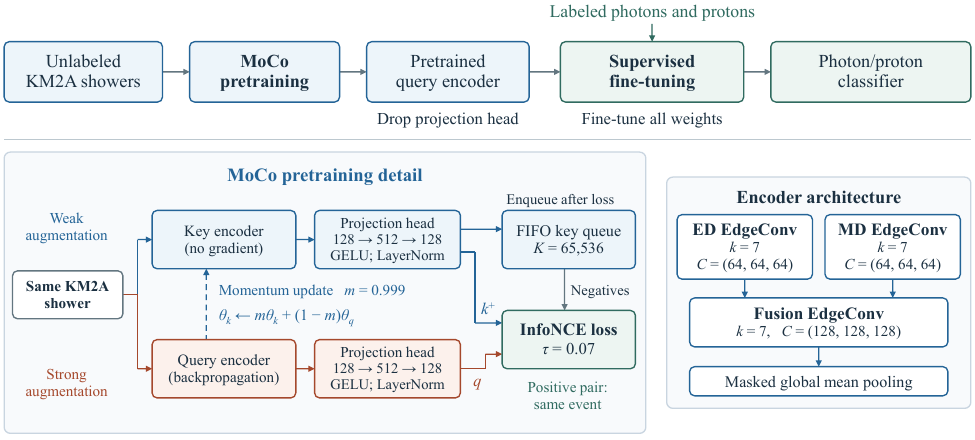}
  \caption{Two-stage semi-supervised learning workflow. The top row shows how the pretrained query encoder is transferred to photon--proton classification. The lower diagram shows how weak and strong views of the same unlabeled shower form a positive pair during pretraining. Both encoders use the dual-stream architecture in Fig.~\ref{fig:dualstream-encoder}.}
  \label{fig:moco-pretraining}
\end{figure*}

Figure~\ref{fig:moco-pretraining} illustrates the two-stage semi-supervised workflow based on MoCo \cite{He2020MoCo}. During pretraining, the query encoder and a two-layer MLP projection head ($128 \rightarrow 512 \rightarrow 128$) are updated by backpropagation, while the key encoder parameters track an exponential moving average of the query network to maintain a consistent dictionary queue of negative representations from preceding minibatches. Given an $\ell_2$-normalized query projection $q_i$, its positive key $k_i$ from the twin view of the same shower, and a queue of negative keys $\{k_j\}$ from other showers, we minimize the InfoNCE loss,
\begin{equation}
  \mathcal{L}_i =
  -\log
  \frac{\exp(q_i^\top k_i/\tau)}
       {\exp(q_i^\top k_i/\tau)+\sum_j \exp(q_i^\top k_j/\tau)},
  \label{eq:moco-loss}
\end{equation}
with temperature $\tau = 0.07$ and queue size $65{,}536$. Pretraining is performed on approximately $14.9\times 10^6$ simulated showers without access to class labels, and the pretrained checkpoint is chosen via downstream linear-probe validation with the encoder weights frozen.

To transfer the representation to photon--proton classification, the contrastive projection head is discarded and replaced by the classification head in Fig.~\ref{fig:dualstream-encoder}. Both the encoder and the classifier are then fine-tuned end-to-end on labeled events using a discriminative learning-rate schedule that assigns a smaller learning rate to the pretrained encoder than to the randomly initialized classification head, preventing early gradient updates from distorting the pretrained features.

To isolate the impact of self-supervised pretraining, we benchmark semi-supervised fine-tuning against a \emph{from-scratch} baseline that initializes the identical dual-stream network randomly and trains all layers with a uniform learning rate on the exact same labeled subsets. Across 14 labeled sample sizes ranging from $1$ to $10^6$ events per class, both approaches are evaluated on common held-out datasets; multiple independent training seeds are run in the small-sample regime ($50$ runs at $1$ event per class and $10$ runs for $2$--$300$ events per class) to quantify run-to-run variance. Architectural hyperparameters and evaluation protocols are detailed in \ref{app:network-config} and \ref{app:evaluation}.

\begin{figure*}[!t]
  \centering
  \begin{subfigure}[t]{\pairedpanelwidth}
    \centering
    \includegraphics[width=\linewidth]{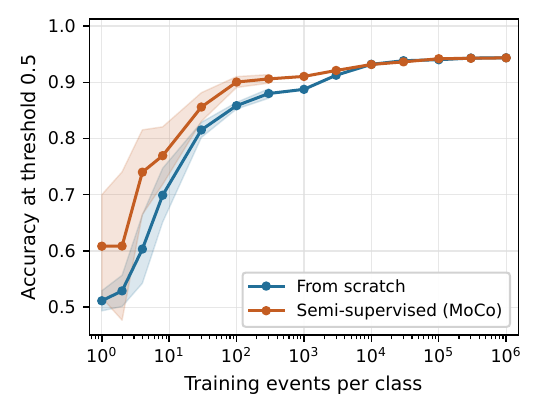}
    \caption{Classification accuracy at $p_\gamma \ge 0.5$.}
    \label{fig:label-scaling-acc}
  \end{subfigure}
  \hfill
  \begin{subfigure}[t]{\pairedpanelwidth}
    \centering
    \includegraphics[width=\linewidth]{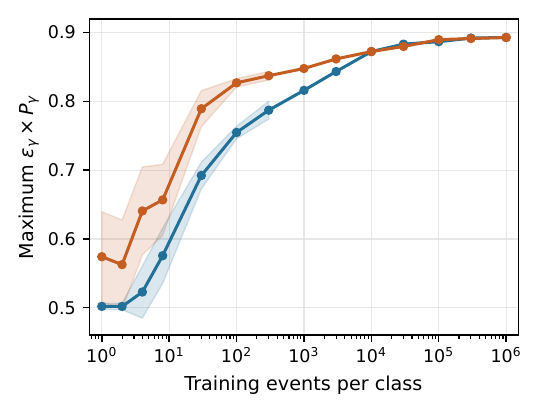}
    \caption{Maximum photon efficiency--purity product.}
    \label{fig:label-scaling-effpur}
  \end{subfigure}
  \caption{Label-scaling comparison between MoCo semi-supervised fine-tuning and training from scratch on an independent balanced test set ($6\times 10^5$ events per class). Panel (a) shows classification accuracy at a fixed score threshold of $0.5$; panel (b) shows the maximum $\epsilon_\gamma P_\gamma$ across score thresholds. Markers indicate mean values and shaded bands denote one sample standard deviation across repeated training seeds.}
  \label{fig:label-scaling}
\end{figure*}

\section{Label Efficiency and Scaling Behavior}
\label{sec:scaling}

\subsection{Evaluation Metrics}

On the class-balanced test sample ($6\times 10^5$ photons and $6\times 10^5$ protons), we evaluate label-scaling performance using two metrics: classification accuracy at the nominal threshold $p_\gamma = 0.5$, and the maximum product of photon efficiency $\epsilon_\gamma$ and purity $P_\gamma$ across score thresholds, where $\epsilon_\gamma$ is the fraction of true photons retained and $P_\gamma$ is the photon fraction among accepted candidates. Evaluating $\max(\epsilon_\gamma P_\gamma)$ provides a threshold-independent summary of signal retention and background rejection across models whose score calibration can shift at very small sample sizes.

To assess sensitivity at calibrated operating points, we use the quality factor
\begin{equation}
  Q = \frac{\epsilon_\gamma}{\sqrt{\epsilon_{\rm p}}},
  \label{eq:q-factor}
\end{equation}
where $\epsilon_{\rm p}$ is the surviving fraction of background protons. In the background-dominated regime typical of ground-based gamma-ray astronomy, the Li--Ma detection significance \cite{1983ApJ...272..317L} scales approximately as $N_{\rm s}/\sqrt{N_{\rm b}}$; under fixed exposure, $Q$ therefore directly measures the multiplicative gain in point-source significance achieved by hadron rejection.

\subsection{Dependence on Labeled Sample Size}

Figure~\ref{fig:label-scaling} compares semi-supervised fine-tuning against from-scratch training across six orders of magnitude in labeled training size, from $1$ to $10^6$ events per class. Because both curves share the exact same dual-stream architecture and labeled training splits, the separation between them isolates the contribution of unlabeled MoCo pretraining.

In the extreme few-shot regime, randomly initialized networks struggle to extract generalizable shower features: with a single labeled event per class ($50$ independent runs), from-scratch training remains near random guessing with an accuracy of $51.1\% \pm 1.8\%$ and $\max(\epsilon_\gamma P_\gamma) = 0.502 \pm 0.004$, whereas fine-tuning the pretrained encoder already achieves $60.8\% \pm 9.2\%$ accuracy and $\max(\epsilon_\gamma P_\gamma) = 0.574 \pm 0.065$. The advantage of pretraining becomes most pronounced across the low-to-moderate label regime ($4$--$10^3$ events per class), where run-to-run variance narrows rapidly and semi-supervised models reach strong discrimination with roughly an order of magnitude fewer labels than training from scratch. Specifically, with only $30$ labeled events per class, MoCo fine-tuning attains $\max(\epsilon_\gamma P_\gamma) = 0.789 \pm 0.026$ ($85.6\% \pm 2.6\%$ accuracy), matching the from-scratch baseline trained on $300$ events per class ($0.787 \pm 0.013$). At $100$ labeled events per class, pretraining boosts mean accuracy from $85.8\% \pm 0.6\%$ to $90.0\% \pm 1.0\%$ and raises $\max(\epsilon_\gamma P_\gamma)$ from $0.755 \pm 0.009$ to $0.827 \pm 0.006$, surpassing from-scratch training with $1000$ events per class ($88.7\%$ accuracy and $0.816$ in $\max(\epsilon_\gamma P_\gamma)$).

Once the labeled training set exceeds approximately $10^4$ events per class, direct supervision provides sufficient gradient signal for the randomly initialized network to learn an equally effective representation, and the two curves converge closely—reaching $94.3\%$--$94.4\%$ accuracy and $\max(\epsilon_\gamma P_\gamma) = 0.893$ at $10^6$ events per class.

\FloatBarrier
\begin{figure*}[!t]
  \centering
  \begin{subfigure}[t]{\pairedpanelwidth}
    \centering
    \includegraphics[width=\linewidth]{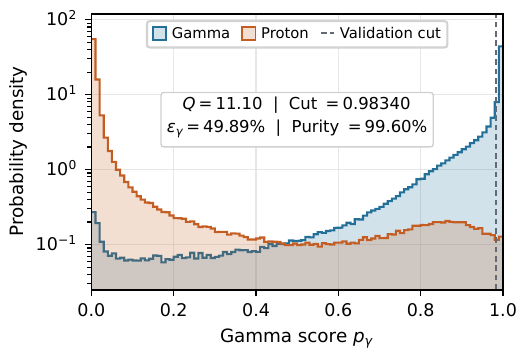}
    \caption{Test photon-score distribution.}
    \label{fig:semisupervised-score}
  \end{subfigure}
  \hfill
  \begin{subfigure}[t]{\pairedpanelwidth}
    \centering
    \includegraphics[width=\linewidth]{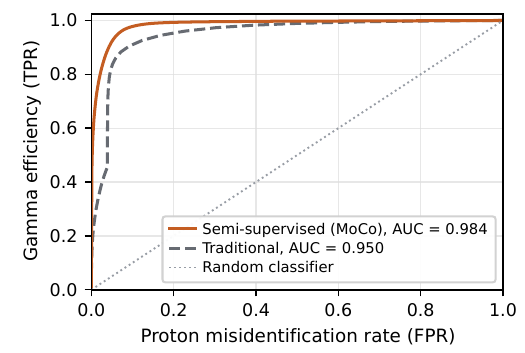}
    \caption{Receiver operating characteristic (ROC) curves.}
    \label{fig:semisupervised-roc}
  \end{subfigure}
  \caption{Global discrimination performance of the full-sample semi-supervised classifier on the independent test set: (a) photon and proton score distributions with the validation-calibrated cut indicated by the dashed line, and (b) ROC comparison against the traditional $R_{\mu/e}$ baseline.}
  \label{fig:semisupervised-comparison}
\end{figure*}

\begin{figure*}[!t]
  \centering
  \begin{subfigure}[t]{\pairedpanelwidth}
    \centering
    \stackplots{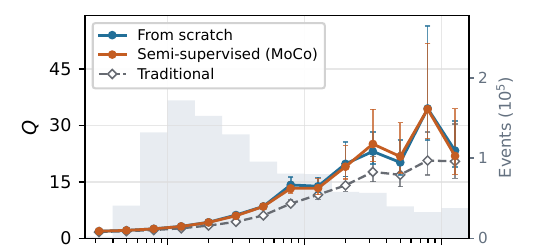}{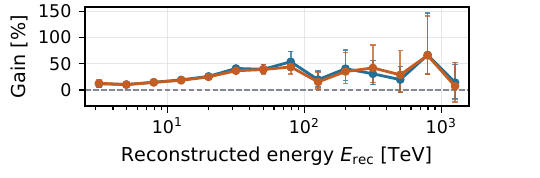}
    \caption{Dependence on reconstructed energy.}
    \label{fig:differential-energy-q}
  \end{subfigure}
  \hfill
  \begin{subfigure}[t]{\pairedpanelwidth}
    \centering
    \stackplots{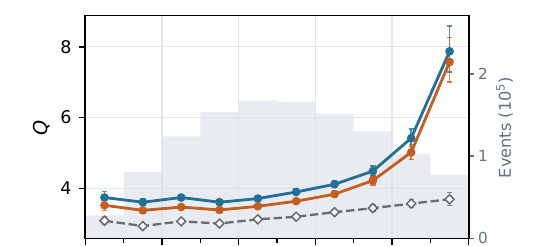}{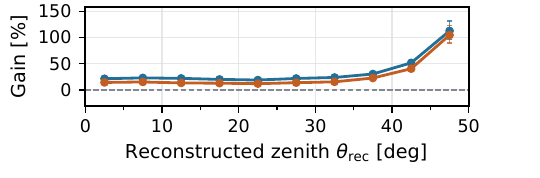}
    \caption{Dependence on reconstructed zenith angle.}
    \label{fig:differential-zenith-q}
  \end{subfigure}
  \caption{Discrimination performance across (a) reconstructed energy $E_{\rm rec}$ and (b) reconstructed zenith angle $\theta_{\rm rec}$ for the semi-supervised classifier, the from-scratch network, and the traditional $R_{\mu/e}$ baseline. Top subpanels show the test quality factor $Q$ overlaid on pre-selection event-count histograms (shaded, right axis); bottom subpanels show the percentage gain in $Q$ relative to $R_{\mu/e}$. Selection thresholds are calibrated in $0.2$-decade validation energy bins and applied unchanged to test events; panel (b) aggregates events across $10^{0.5}$--$10^4~\mathrm{TeV}$ in $5^\circ$ zenith bins. Vertical error bars denote $95\%$ paired-bootstrap confidence intervals.}
  \label{fig:differential}
\end{figure*}

\section{Discrimination Performance at Full Label Scale}
\label{sec:performance}

We next examine the physical discrimination characteristics of the classifiers trained at the full labeled scale of $10^6$ events per class. To mirror realistic analysis workflows without test-set tuning, operating thresholds for all three methods—semi-supervised, from-scratch, and traditional $R_{\mu/e}$—are calibrated exclusively on an independent validation sample ($6\times 10^5$ events per class) by maximizing $Q$ subject to a minimum photon efficiency of $\epsilon_\gamma > 0.5$ and at least one surviving background proton, and are then frozen for evaluation on the held-out test sample ($6\times 10^5$ events per class). Because the $\epsilon_\gamma > 0.5$ floor is enforced on the validation set, statistical fluctuations on the independent test sample can yield measured photon efficiencies marginally below $50\%$.

\subsection{Score Distributions and ROC Comparison}

Figure~\ref{fig:semisupervised-comparison} characterizes the global classification behavior of the semi-supervised model across the full $10^{0.5}$--$10^4~\mathrm{TeV}$ test sample. As shown in Fig.~\ref{fig:semisupervised-score}, the network concentrates proton showers sharply near $p_\gamma = 0$ and photon showers near $p_\gamma = 1$, spanning more than three orders of magnitude in probability density separation. At the validation-calibrated global threshold ($p_\gamma \ge 0.98340$), the semi-supervised classifier achieves $Q = 11.10$ at $\epsilon_\gamma = 49.89\%$ (corresponding to a balanced-sample purity of $99.60\%$), matching the full-sample from-scratch network ($Q = 11.04$ at $\epsilon_\gamma = 49.86\%$) and nearly tripling the global quality factor of the recalibrated $R_{\mu/e}$ baseline ($Q = 3.78$; Table~\ref{tab:validation-global-cuts}). Figure~\ref{fig:semisupervised-roc} shows the corresponding ROC curves, where the semi-supervised classifier reaches an area under the curve (AUC) of $0.984$, compared with $0.950$ for $R_{\mu/e}$.

\subsection{Dependence on Energy and Zenith Angle}

Figure~\ref{fig:differential} evaluates discrimination performance as a function of reconstructed energy and zenith angle. Following standard KM2A binning \cite{LHAASO2021CrabPerformance,Li2025MLBackgroundRejection}, validation thresholds are optimized independently within $0.2$-decade intervals of $\log_{10}(E_{\rm rec}/\mathrm{TeV})$ (Table~\ref{tab:traditional-energy-cuts}).

As seen in Fig.~\ref{fig:differential-energy-q}, the quality factor rises steadily with energy for all three methods because higher-energy cascades trigger larger hit multiplicities and yield clearer muon-to-electromagnetic contrast. Consistent with the large-sample convergence seen in Section~\ref{sec:scaling}, the semi-supervised and from-scratch networks track each other closely across energy while outperforming the traditional $R_{\mu/e}$ cut throughout the displayed range. Relative $Q$-factor gains over $R_{\mu/e}$ grow from $10\%$--$18\%$ below $15~\mathrm{TeV}$ to $35\%$--$44\%$ across the well-populated $25$--$100~\mathrm{TeV}$ region—for instance, reaching a $43.9\%$ improvement in the $63.1$--$100~\mathrm{TeV}$ bin ($Q = 13.29$ versus $9.24$). Above several hundred TeV, near-complete proton rejection leaves very few surviving background events in the test sample, inflating statistical uncertainties: in the $631$--$1000~\mathrm{TeV}$ interval, only $9$ (semi-supervised) and $8$ (from-scratch) test protons survive selection compared with $17$ for $R_{\mu/e}$, yielding wide $95\%$ bootstrap intervals ($29\%$--$141\%$ around the nominal $66\%$ gain).

Figure~\ref{fig:differential-zenith-q} shows the corresponding zenith-angle dependence across $0^\circ$--$50^\circ$ in $5^\circ$ bins, obtained by applying the energy-binned validation thresholds to each event prior to angular aggregation without re-optimizing cuts in zenith. Both neural models maintain clear, stable improvements over $R_{\mu/e}$ across all inclinations, delivering $12\%$--$23\%$ gains for $\theta_{\rm rec} < 40^\circ$ and rising to $41\%$ at $40^\circ$--$45^\circ$ and $105\%$ at $45^\circ$--$50^\circ$ ($Q = 7.57$ versus $3.70$ for semi-supervised training). Because atmospheric slant depth increases with zenith angle, higher-inclination bins preferentially sample higher-energy showers above trigger threshold, which naturally drives the upward trend of the energy-pooled $Q$ curves at large $\theta_{\rm rec}$.

\FloatBarrier
\section{Physical Organization of the Pretrained Representation}
\label{sec:representation}

\begin{table*}[!t]
  \centering
  \caption{Symbolic physical proxies for the four leading principal components (PCs) of the frozen pretrained encoder. EVR denotes the fraction of total 128-dimensional representation variance explained by each PC, and $R^2$ quantifies proxy fidelity on $4\times 10^5$ held-out events.}
  \label{tab:physical-proxy-pcs}
  \scriptsize
  \setlength{\tabcolsep}{3.5pt}
  \renewcommand{\arraystretch}{1.35}
  \begin{tabularx}{\textwidth}{@{}>{\centering\arraybackslash}m{0.045\textwidth} >{\centering\arraybackslash}m{0.055\textwidth} >{\raggedright\arraybackslash}m{0.47\textwidth} >{\raggedright\arraybackslash}X >{\centering\arraybackslash}m{0.055\textwidth}@{}}
    \toprule
    PC & EVR & Symbolic physical proxy & Inputs and physical interpretation & $R^2$ \\
    \midrule
    PC1 & 61.94\% &
    \pcformula{\widehat{\mathrm{PC}}_1 \simeq
    1.167F_{\rm M}
    +0.0864L_{{\rm E},50}\overline{T}_{\rm M}^{\,2}
    -0.0567} &
    3 inputs: $F_{\rm M}$, $L_{{\rm E},50}$, $\overline{T}_{\rm M}$.
    Overall shower scale and MD multiplicity. &
    0.956 \\
    PC2 & 12.60\% &
    \pcformulaTwoLine{\begin{aligned}
    \widehat{\mathrm{PC}}_2 \simeq{}&
    0.693F_{\rm M}+0.0341-0.693(F_{\rm M}+0.458)\\
    &\times(0.0961\overline{L}_{\rm M}-0.204R_{\rm trad})
    (T_{{\rm E},90}+5.023)
    \end{aligned}} &
    4 inputs: $F_{\rm M}$, $\overline{L}_{\rm M}$, $T_{{\rm E},90}$, $R_{\rm trad}$.
    Muon content conditioned on shower size. &
    0.917 \\
    PC3 & 9.45\% &
    \pcformulaTwoLine{\begin{aligned}
    \widehat{\mathrm{PC}}_3 \simeq{}&
    -0.0166\overline{T}_{\rm M}^{\,2}
    (T_{{\rm M},50}-T_{{\rm M},90})
    (T_{{\rm M},90}+T_{{\rm E},50})\\
    &-0.276+\frac{0.344}{R_{\rm hit}+2.000}
    \end{aligned}} &
    5 inputs: $R_{\rm hit}$, $T_{{\rm M},50}$, $\overline{T}_{\rm M}$,
    $T_{{\rm M},90}$, $T_{{\rm E},50}$.
    Nonlinear coupling of muon fraction and front timing. &
    0.921 \\
    PC4 & 4.48\% &
    \pcformulaThreeLine{\begin{aligned}
    \widehat{\mathrm{PC}}_4 \simeq{}&
    -0.187C_N+0.0710W^2-0.0401\\
    &+0.0710(0.212T_{{\rm E},50}+T_{{\rm E},90})
    (\overline{T}_{\rm E}+1.833)^2
    \tanh(L_{{\rm M},50})
    \end{aligned}} &
    6 inputs: $C_N$, $T_{{\rm E},50}$, $T_{{\rm E},90}$,
    $\overline{T}_{\rm E}$, $W$, $L_{{\rm M},50}$.
    Hit-count ratio, timing spread, and relative MD/ED lateral width. &
    0.870 \\
    \bottomrule
  \end{tabularx}
\end{table*}

To investigate what physical information the model learns during pretraining, we inspect the 128-dimensional latent space of the frozen pretrained encoder prior to any supervised fine-tuning. Applying principal component analysis (PCA) to encoder embeddings $\boldsymbol{h}$, we project each event onto the covariance eigenvectors $\{\boldsymbol{v}_k\}$ ordered by decreasing eigenvalue:
\begin{equation}
  \mathrm{PC}_k =
  \boldsymbol{v}_k^\top
  \left(\boldsymbol{h}-\boldsymbol{\mu}_h\right),
  \label{eq:pc-coordinate}
\end{equation}
where $\boldsymbol{\mu}_h$ is the sample mean embedding. Remarkably, the top four principal components alone account for $88.5\%$ of the total representation variance ($61.94\%$, $12.60\%$, $9.45\%$, and $4.48\%$), indicating that contrastive learning compresses shower-to-shower variations into a compact, low-dimensional manifold.

To translate these abstract latent axes into familiar air-shower physics, we fit compact analytical surrogates $\widehat{\mathrm{PC}}_k$ as functions of event-level physical observables using PySR symbolic regression~\cite{Cranmer2023PySR}. Although the neural encoder itself receives only raw hit clouds (Eq.~\eqref{eq:hit-features}), we supply PySR with standardized event-summary observables defined via
\begin{equation}
  \mathcal{Z}(x)=
  \frac{x-\langle x\rangle_{\rm fit}}
       {\sigma_{\rm fit}(x)},
  \label{eq:proxy-standardization}
\end{equation}
where $\langle x\rangle_{\rm fit}$ and $\sigma_{\rm fit}(x)$ denote the mean and standard deviation on the fitting sample (\ref{app:representation}). For each detector stream $D\in\{{\rm E},{\rm M}\}$ with $n_D$ selected input hits, hit arrival times $\{t_{D,j}\}$, and log-amplitudes $\ell_{D,j}=\log_{10}(\mathrm{PE}_{D,j})$, we form standardized timing and charge summaries:
\begingroup
\allowdisplaybreaks[1]
\begin{align}
  \overline{T}_D
    &=\mathcal{Z}\!\left(\frac{1}{n_D}\sum_{j=1}^{n_D}t_{D,j}\right),\notag\\*
  T_{D,p}
    &=\mathcal{Z}\!\left(\operatorname{quant}_{p}\{t_{D,j}\}_{j=1}^{n_D}\right),\notag\\
  \overline{L}_D
    &=\mathcal{Z}\!\left(\frac{1}{n_D}\sum_{j=1}^{n_D}\ell_{D,j}\right),\notag\\*
  L_{D,50}
    &=\mathcal{Z}\!\left(\operatorname{quant}_{50}\{\ell_{D,j}\}_{j=1}^{n_D}\right),
  \label{eq:proxy-hit-summaries}
\end{align}
\endgroup
where $\operatorname{quant}_{p}$ denotes the $p$th within-event percentile (so that, e.g., $T_{{\rm E},90}$ measures the standardized 90th-percentile ED arrival time and $L_{{\rm M},50}$ the standardized median MD log-amplitude). Multiplicity and composition-sensitive observables enter through the filtered MD multiplicity $F_{\rm M}=\mathcal{Z}(n_{\rm filt,MD})$, the standardized traditional ratio $R_{\rm trad}=\mathcal{Z}(R_{\mu/e})$, and two hit-count ratios,
\begin{equation}
  \begin{aligned}
    R_{\rm hit}
      &=\mathcal{Z}\!\left(\frac{n_{\rm hit,M}+1}{n_{\rm hit,E}+1}\right),\\
    C_N
      &=\mathcal{Z}\!\left(\log_{10}\frac{n_{\rm M}+1}{n_{\rm E}+1}\right),
  \end{aligned}
  \label{eq:proxy-count-ratios}
\end{equation}
where $n_{\rm hit,D}$ counts all recorded sub-array hits prior to input truncation and unit offsets prevent division by zero. Finally, lateral shower geometry is summarized by $W$, the standardized ratio of the major-axis lateral widths of the MD and ED hit footprints. Proxy accuracy on held-out events is quantified by the coefficient of determination,
\begin{equation}
  R^2 =
  1-\frac{\sum_i(y_i-\hat{y}_i)^2}
           {\sum_i(y_i-\bar{y})^2},
  \label{eq:proxy-r2}
\end{equation}
comparing true PCA coordinates $y_i$ against symbolic predictions $\hat{y}_i$ around the evaluation-sample mean $\bar{y}$.

\begin{figure*}[!t]
  \centering
  \captionsetup{skip=6pt}
  \captionsetup[subfigure]{skip=2pt}
  \begin{subfigure}[t]{0.290\textwidth}
    \centering
    \includegraphics[width=\linewidth]{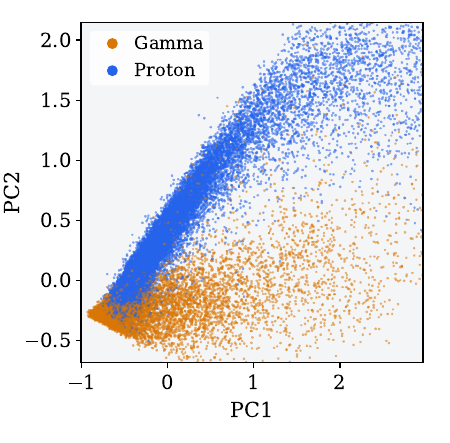}
    \caption{Class distribution in PC1--PC2.}
    \label{fig:pc12-class}
  \end{subfigure}
  \hfill
  \begin{subfigure}[t]{0.335\textwidth}
    \centering
    \includegraphics[width=\linewidth]{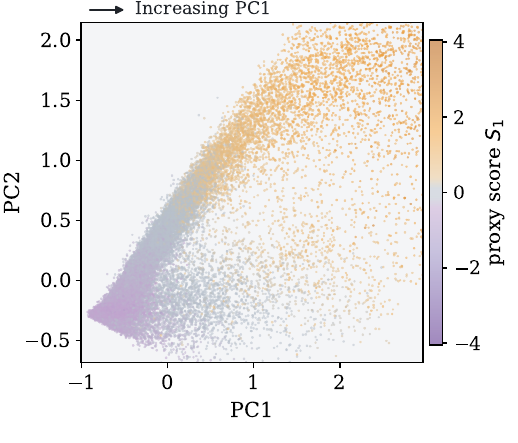}
    \caption{$S_1$: decorrelated PC1 proxy.}
    \label{fig:pc12-s1}
  \end{subfigure}
  \hfill
  \begin{subfigure}[t]{0.335\textwidth}
    \centering
    \includegraphics[width=\linewidth]{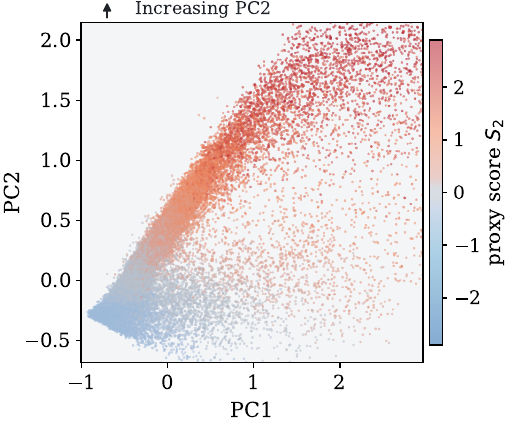}
    \caption{$S_2$: decorrelated PC2 proxy.}
    \label{fig:pc12-s2}
  \end{subfigure}

  \vspace{0.3em}

  \begin{subfigure}[t]{0.290\textwidth}
    \centering
    \includegraphics[width=\linewidth]{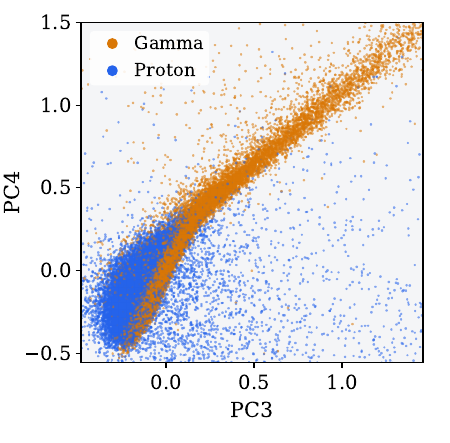}
    \caption{Class distribution in PC3--PC4.}
    \label{fig:pc34-class}
  \end{subfigure}
  \hfill
  \begin{subfigure}[t]{0.335\textwidth}
    \centering
    \includegraphics[width=\linewidth]{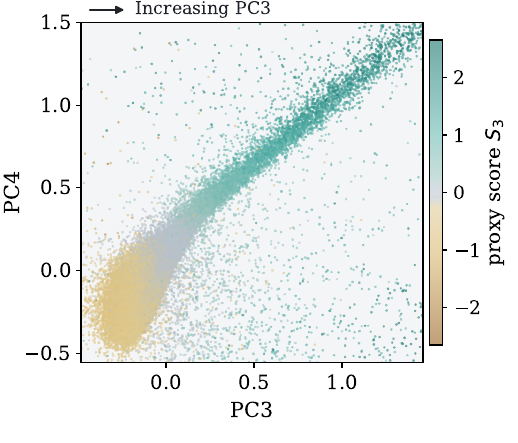}
    \caption{$S_3$: decorrelated PC3 proxy.}
    \label{fig:pc34-s3}
  \end{subfigure}
  \hfill
  \begin{subfigure}[t]{0.335\textwidth}
    \centering
    \includegraphics[width=\linewidth]{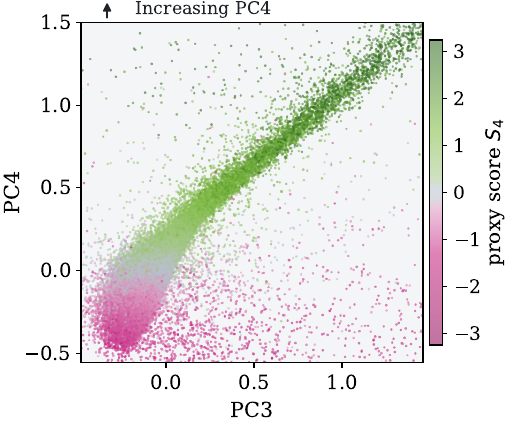}
    \caption{$S_4$: decorrelated PC4 proxy.}
    \label{fig:pc34-s4}
  \end{subfigure}
  \caption{Physical organization of the frozen pretrained encoder across the PC1--PC2 (top) and PC3--PC4 (bottom) subspaces. Left panels (a, d) show true photon and proton distributions; middle and right panels (b, c, e, f) color the same events by the linearly decorrelated physical proxy scores $S_1$--$S_4$, with arrows indicating increasing PCA coordinate values.}
  \label{fig:physical-atlas}
\end{figure*}

Table~\ref{tab:physical-proxy-pcs} presents the resulting symbolic expressions, which achieve held-out $R^2$ values between $0.870$ and $0.956$ and collectively account for $93.4\%$ of the variance within the four-PC subspace. Across these four components, a clear physical hierarchy emerges.

First, \emph{overall shower scale} ($\mathrm{PC}_1$, $61.94\%$ EVR, $R^2 = 0.956$) is dominated linearly by the filtered MD multiplicity $F_{\rm M}$, with a secondary modulation from median ED charge $L_{{\rm E},50}$ and mean MD arrival time $\overline{T}_{\rm M}$, ordering events primarily by overall shower size and hit multiplicity. Second, \emph{size-conditioned muon content} ($\mathrm{PC}_2$, $12.60\%$ EVR, $R^2 = 0.917$) couples $F_{\rm M}$ multiplicatively with the traditional muon-to-electromagnetic ratio $R_{\rm trad}$, mean MD amplitude $\overline{L}_{\rm M}$, and late-arriving ED hits $T_{{\rm E},90}$, isolating relative muon abundance at a given shower scale—precisely the primary physical discriminator between hadronic and electromagnetic cascades. Third, \emph{timing--composition coupling and lateral morphology} ($\mathrm{PC}_3$, $9.45\%$ EVR, $R^2 = 0.921$; $\mathrm{PC}_4$, $4.48\%$ EVR, $R^2 = 0.870$) combine MD-to-ED hit ratios ($R_{\rm hit}$ and $C_N$) with shower-front arrival-time tails ($T_{{\rm M},50}-T_{{\rm M},90}$, $T_{{\rm E},50}$, and $T_{{\rm E},90}$) and the relative MD/ED lateral width $W$, capturing higher-order differences in shower-front thickness and lateral hit spread.

Whereas the PCA coordinates are mutually orthogonal by construction, their fitted symbolic proxies share common physical inputs (such as $F_{\rm M}$) and therefore retain residual linear correlations. Following Ref.~\cite{Vent2026QuarkGluonTaggers}, we apply sequential Gram--Schmidt orthogonalization to isolate the non-redundant physical variation captured by each successive proxy and align it with the orthogonal PCA basis. Writing $P_k \equiv \widehat{\mathrm{PC}}_k$ in order of decreasing PCA variance, we project out preceding scores via ordinary least squares on the fitting sample and standardize each residual:
\begin{equation}
  \begin{aligned}
    P_k^\perp
      &=P_k-\langle P_k\rangle_{\rm fit}
        -\sum_{j<k}\beta_{kj}S_j,\\
    S_k&=\frac{P_k^\perp}{\sigma_{\rm fit}(P_k^\perp)},
  \end{aligned}
  \label{eq:physical-score-orthogonalization}
\end{equation}
with the sum empty for $k=1$. Applying this frozen transformation to held-out showers yields zero-mean, unit-variance scores $S_1$--$S_4$ whose color gradients in Fig.~\ref{fig:physical-atlas} align cleanly with the corresponding PCA axes. Most notably, Figs.~\ref{fig:pc12-class} and \ref{fig:pc34-class} show that photon and proton showers already segregate into distinct branches in both the PC1--PC2 and PC3--PC4 planes before a single class label is exposed to the network. Because contrastive pretraining has already organized the embedding space along shower scale, relative muon content, timing spread, and lateral footprint, downstream fine-tuning requires very few labeled examples to orient an accurate decision boundary.
\FloatBarrier

\section{Conclusions and Outlook}
\label{sec:conclusions}

We have developed and evaluated a semi-supervised photon--proton discrimination framework for LHAASO-KM2A that integrates a physics-informed dual-stream ParticleNet architecture with MoCo contrastive pretraining on unlabeled air showers. Routing ED and MD hit clouds through separate EdgeConv branches assigns dedicated MLP weights to learn the dense electromagnetic shower front and the sparse muonic component independently—avoiding the representational interference of forcing a single shared branch to process both regimes simultaneously—before combining them in the cross-detector fusion graph. Across a comprehensive label-scaling study spanning $1$ to $10^6$ labeled events per class, self-supervised pretraining yields substantial gains over random initialization whenever labeled examples are scarce, reducing the number of labeled showers needed to match from-scratch performance by roughly an order of magnitude in the low-label regime while converging smoothly to the fully supervised limit once labeled data exceed $\sim 10^4$ events per class.

At the full training scale of $10^6$ labeled events per class, evaluation on an independent test sample with validation-calibrated thresholds demonstrates strong background rejection: the semi-supervised classifier achieves an ROC AUC of $0.984$ and a global quality factor of $Q = 11.10$, consistently outperforming the traditional $R_{\mu/e}$ ratio across reconstructed energy and zenith angle—improving $Q$ by $44\%$ at $63.1$--$100~\mathrm{TeV}$ and by $105\%$ at $45^\circ$--$50^\circ$. Furthermore, PCA and symbolic regression of the frozen pretrained encoder show that four latent dimensions capture $88.5\%$ of the total representation variance and map closely ($R^2 = 0.870$--$0.956$) onto interpretable shower observables: overall shower scale, size-conditioned muon abundance, front arrival-time structure, and relative lateral hit width. Contrastive pretraining thus uncovers physically meaningful shower information without label supervision, naturally encoding key features that directly facilitate photon--proton discrimination.

Several natural extensions follow from this study. First, we plan to apply this framework to LHAASO-KM2A observational data, validating source detection significance on established gamma-ray standard candles before extending it to broader astrophysical analyses—including sky-survey searches for faint sources, morphological studies of extended emitters, precision energy-spectrum measurements up to PeV energies, and diffuse gamma-ray analyses. Second, the strong label efficiency demonstrated here motivates pretraining the dual-stream encoder directly on abundant unlabeled experimental triggers before fine-tuning with labeled simulations or pure gamma-ray calibration samples—a hybrid strategy that can learn authentic detector responses and mitigate systematic discrepancies between Monte Carlo simulations and real data. Finally, building on our latent-space proxy analysis, we aim to investigate message-passing attributions within the cross-detector fusion graph to further clarify how hit-level timing and spatial correlations drive event-by-event classification decisions.

\begin{samepage}
\section*{Acknowledgements}

This work is supported by the LHAASO Digital and Intelligent Upgrade Project (No.~\mbox{2406-000000-04-02-694150}).
\par
\end{samepage}

\appendix
\makeatletter
\@addtoreset{table}{section}
\makeatother
\renewcommand{\theHtable}{appendix.\Alph{section}.\arabic{table}}
\section{Sample Selection and Input Preprocessing}
\label{app:sample-inputs}

\subsection{Event Reconstruction and Quality Cuts}

Simulated photon and proton air showers are required to pass identical reconstruction and quality criteria prior to analysis:
\begin{equation}
  \begin{aligned}
    &n_{\rm pe1}>10,\quad n_{\rm pe2}>0,\quad
      n_{\rm pe1}>2n_{\rm pe2},\\
    &0<\theta_{\rm rec}<50/57.3,\quad n_{\rm filte}>10,\\
    &0.6<e_{\rm age,rec}<2.4,\quad r_{\rm edge,rec}>20~{\rm m},\\
    &n_{\rm trige}\geq20,\quad n_{\rm hitm}>10.
  \end{aligned}
  \label{eq:app-event-selection}
\end{equation}
Here $\theta_{\rm rec}$ is the reconstructed zenith angle in radians. The electromagnetic particle counts $n_{\rm pe1}$ and $n_{\rm pe2}$ integrate the ED signal within $100~\mathrm{m}$ and within the $40$--$100~\mathrm{m}$ radial annulus around the reconstructed core, respectively, over a shower-front arrival-time window of $[-30, 50]~\mathrm{ns}$, whereas the filtered ED multiplicity $n_{\rm filte}$ is evaluated within $200~\mathrm{m}$ and $[-50, 100]~\mathrm{ns}$. The quantities $e_{\rm age,rec}$, $r_{\rm edge,rec}$, and $n_{\rm trige}$ denote the reconstructed Nishimura--Kamata--Greisen (NKG) lateral shower age, the distance from the reconstructed core to the array boundary, and the number of triggered EDs, respectively; $n_{\rm hitm}$ is the total number of recorded MD hits prior to hit-level filtering. Details of KM2A detector response and trigger logic are given in Refs.~\cite{ZHANG2017429,LV201534,Zuo2015KM2AMD,WU201841}.

\subsection{Hit Truncation and Feature Normalization}

Within each event, ED and MD hits satisfying $\mathrm{PE} > 1$ are ordered by decreasing signal amplitude, retaining up to $280$ ED hits and $176$ MD hits (zero-padded with hit masks for events below the cap). Writing $\ell_{\rm PE} = \log_{10}(\mathrm{PE})$, each raw hit feature in Eq.~\eqref{eq:hit-features} is standardized by an affine transformation and optional range clipping before entering the network, as summarized in Table~\ref{tab:normalization}.

\begin{table}[!htbp]
  \centering
  \caption{Hit-level input features, pre-normalization physical units, affine transformations, and clipping bounds.}
  \label{tab:normalization}
  \small
  \setlength{\tabcolsep}{3pt}
  \renewcommand{\arraystretch}{1.15}
  \begin{tabularx}{\linewidth}{@{}l>{\raggedright\arraybackslash}Xlc@{}}
    \toprule
    Input & Physical quantity & Transformation & Clipping\\
    \midrule
    $u,v$ & Transverse core coordinates (m) & $1.67\times10^{-3}x$ & $[-5,5]$\\
    $w$ & Shower-front time residual (m) & $1.67\times10^{-3}w$ & $[-5,5]$\\
    $r$ & Spatiotemporal norm (m) & $(r-700)\times1.82\times10^{-3}$ & $[-5,5]$\\
    $\ell_{\rm PE}$ & Log signal amplitude & $(\ell_{\rm PE}-1.6)\times2$ & $[-16,16]$\\
    $t$ & Raw hit arrival time (ns) & $(t-5300)\times10^{-3}$ & None\\
    \bottomrule
  \end{tabularx}
\end{table}
\FloatBarrier

\section{Network Hyperparameters and Pretraining Setup}
\label{app:network-config}

Table~\ref{tab:network-configuration} summarizes the architectural and MoCo hyperparameters of the dual-stream encoder. Contrastive pretraining is conducted on an unlabeled dataset of $14{,}938{,}584$ simulated showers ($11{,}241{,}356$ photons and $3{,}697{,}228$ protons with class labels withheld) that is strictly disjoint from all validation and test splits.

\begin{table}[!htbp]
  \centering
  \caption{Dual-stream ParticleNet and MoCo pretraining configuration.}
  \label{tab:network-configuration}
  \small
  \setlength{\tabcolsep}{4pt}
  \renewcommand{\arraystretch}{1.18}
  \begin{tabularx}{\linewidth}{@{}>{\raggedright\arraybackslash}Xl@{}}
    \toprule
    Hyperparameter & Value\\
    \midrule
    Graph neighbors per node & $k=7$\\
    ED / MD EdgeConv channels & $(64,64,64)$\\
    Fusion EdgeConv channels & $(128,128,128)$\\
    Pooled event embedding & $128$ dimensions\\
    Projection head dimensions & $128\rightarrow512\rightarrow128$\\
    Projection head layers & GELU with LayerNorm\\
    InfoNCE temperature & $\tau=0.07$\\
    Negative-key queue length & $65{,}536$\\
    Key momentum coefficient & $0.999$\\
    \bottomrule
  \end{tabularx}
\end{table}

Table~\ref{tab:pretraining-augmentation} specifies the stochastic transformations used to generate the weak (key) and strong (query) shower views during contrastive pretraining. Multiplicative amplitude noise (parameterized as a Gaussian perturbation to $\ln\mathrm{PE}$) and arrival-time noise are sampled independently per retained hit, whereas transverse scaling and rotation are sampled per shower and axis reflections are drawn once per axis per minibatch. Arrival-time perturbations modify $t_i$ while keeping the shower-front residual $w_i$ fixed, and the spatiotemporal norm $r_i$ is recomputed from the perturbed $(u_i, v_i)$ and $w_i$ prior to Table~\ref{tab:normalization} normalization.

\begin{table}[!htbp]
  \centering
  \caption{Asymmetric shower augmentations for MoCo pretraining. Noise entries denote zero-mean Gaussian standard deviations; $\mathcal{U}(a,b)$ denotes a uniform distribution.}
  \label{tab:pretraining-augmentation}
  \small
  \setlength{\tabcolsep}{3pt}
  \renewcommand{\arraystretch}{1.15}
  \begin{tabularx}{\linewidth}{@{}>{\raggedright\arraybackslash}Xcc@{}}
    \toprule
    Transformation & Weak (key) & Strong (query)\\
    \midrule
    ED hit-masking probability & $0.10$ & $0.35$\\
    Log-amplitude noise ($\sigma_{\ln\mathrm{PE}}$) & $0.16$ & $0.21$\\
    Arrival-time noise ($\sigma_t$) & $10\,\mathrm{ns}$ & $371\,\mathrm{ns}$\\
    Transverse jitter ($\sigma_{u,v}$) & $4\,\mathrm{m}$ & $56\,\mathrm{m}$\\
    Transverse scale factor & $\mathcal{U}(0.70,1.30)$ & $\mathcal{U}(-0.05,2.05)$\\
    Transverse rotation & $\mathcal{U}(-72^\circ,72^\circ)$ & $\mathcal{U}(-252^\circ,252^\circ)$\\
    Axis reflection probability & $0.10$ & $0.35$\\
    \bottomrule
  \end{tabularx}
\end{table}

For downstream classification and threshold calibration, the validation and test datasets each comprise $6\times 10^5$ photon events and $6\times 10^5$ proton events.
\FloatBarrier

\section{Threshold Calibration and Statistical Procedures}
\label{app:evaluation}

\subsection{Operating-Point Selection and Binning}

For the full-sample comparisons in Section~\ref{sec:performance}, selection cuts are calibrated exclusively on the validation sample by scanning all distinct score thresholds to maximize $Q$ (Eq.~\eqref{eq:q-factor}) subject to $\epsilon_\gamma > 0.5$ and at least one surviving validation proton. Photon candidates satisfy $p_\gamma \ge s^{\rm cut}$ for the neural classifiers or $R_{\mu/e} \le R_{\mu/e}^{\rm cut}$ for the traditional baseline. All calibrated cuts are frozen prior to independent evaluation on the test sample.

Energy-binned performance is evaluated across $18$ intervals defined by the nominal edges
\begin{equation}
  \log_{10}(E_{\rm rec}/{\rm TeV})=0.4,0.6,\ldots,4.0,
  \label{eq:app-energy-bins}
\end{equation}
matching the standard $0.2$-decade KM2A energy grid \cite{LHAASO2021CrabPerformance,Li2025MLBackgroundRejection}; because event selection covers $0.5 \le \log_{10}(E_{\rm rec}/\mathrm{TeV}) \le 4.0$, the lowest bin spans $[0.5, 0.6)$. Intervals are left-closed and right-open, with the upper endpoint included in the final bin. Table~\ref{tab:traditional-energy-cuts} lists the resulting $54$ validation-calibrated energy-dependent thresholds, while Table~\ref{tab:validation-global-cuts} reports the global validation thresholds and corresponding test metrics associated with Fig.~\ref{fig:semisupervised-comparison}.

\begin{table}[!htbp]
\centering
\small
\caption{Energy-binned selection thresholds calibrated on the validation sample and frozen for independent test evaluation. Photon candidates satisfy $p_\gamma \ge s^{\rm cut}$ for the neural models and $R_{\mu/e} \le R_{\mu/e}^{\rm cut}$ for the traditional baseline. Because event selection requires $\log_{10}(E_{\rm rec}/{\rm TeV}) \ge 0.5$, the lowest nominal bin spans $[0.5, 0.6)$. Values are displayed rounded; evaluations use full floating-point precision.}
\label{tab:traditional-energy-cuts}
\setlength{\tabcolsep}{4pt}
\renewcommand{\arraystretch}{1.02}
\begin{tabular}{@{}lrrr@{}}
\toprule
$\log_{10}(E_{\rm rec}/{\rm TeV})$ & $R_{\mu/e}^{\rm cut}$ & $s_{\rm scratch}^{\rm cut}$ & $s_{\rm semi}^{\rm cut}$\\
\midrule
0.4--0.6 & $-1.780592$ & $0.57635784$ & $0.60862398$ \\
0.6--0.8 & $-5.061741$ & $0.63309717$ & $0.62771529$ \\
0.8--1.0 & $-5.063345$ & $0.75673801$ & $0.73104382$ \\
1.0--1.2 & $-5.004104$ & $0.84417260$ & $0.82195014$ \\
1.2--1.4 & $-3.024698$ & $0.92583740$ & $0.91331416$ \\
1.4--1.6 & $-5.666287$ & $0.96906996$ & $0.97157955$ \\
1.6--1.8 & $-5.930561$ & $0.98751277$ & $0.98787397$ \\
1.8--2.0 & $-2.712354$ & $0.99422413$ & $0.99314111$ \\
2.0--2.2 & $-2.687199$ & $0.99696738$ & $0.99724627$ \\
2.2--2.4 & $-2.570027$ & $0.99794942$ & $0.99798191$ \\
2.4--2.6 & $-2.622470$ & $0.99499363$ & $0.99798846$ \\
2.6--2.8 & $-2.714927$ & $0.99693370$ & $0.99851519$ \\
2.8--3.0 & $-2.609799$ & $0.99737787$ & $0.99746168$ \\
3.0--3.2 & $-2.684317$ & $0.99736661$ & $0.99934095$ \\
3.2--3.4 & $-2.626812$ & $0.99902534$ & $0.99873310$ \\
3.4--3.6 & $-2.649034$ & $0.99946398$ & $0.99960297$ \\
3.6--3.8 & $-2.592478$ & $0.99916136$ & $0.99950933$ \\
3.8--4.0 & $-2.471669$ & $0.97617733$ & $0.99169159$ \\
\bottomrule
\end{tabular}
\end{table}

\begin{table}[!htbp]
\centering
\small
\caption{Global validation-calibrated thresholds and independent test performance across $10^{0.5}$--$10^4~\mathrm{TeV}$.}
\label{tab:validation-global-cuts}
\setlength{\tabcolsep}{4pt}
\begin{tabular}{@{}lrrr@{}}
\toprule
Method & Threshold & Test $Q$ & Test $\epsilon_\gamma$\\
\midrule
Traditional ($R_{\mu/e}$) & $-2.16293859$ & $3.784$ & $79.80\%$ \\
From scratch ($p_\gamma$) & $0.98426670$ & $11.044$ & $49.86\%$ \\
Semi-supervised ($p_\gamma$) & $0.98340374$ & $11.097$ & $49.89\%$ \\
\bottomrule
\end{tabular}
\end{table}

In Fig.~\ref{fig:differential-energy-q}, energy bins are plotted when at least ten test protons survive selection with finite $95\%$ bootstrap intervals; the $631$--$1000~\mathrm{TeV}$ bin ($\log_{10}(E_{\rm rec}/\mathrm{TeV}) \in [2.8, 3.0)$, with $17$, $8$, and $9$ surviving test protons for the traditional, from-scratch, and semi-supervised selections) is also shown with its full uncertainty band to illustrate the onset of the sparse-background regime, whereas the four highest bins above $10^{3.2}~\mathrm{TeV}$ are omitted due to severe proton-count depletion. For the zenith projection in Fig.~\ref{fig:differential-zenith-q}, each test event across the full $10^{0.5}$--$10^4~\mathrm{TeV}$ range (including high-energy bins) is first subjected to its fine-energy validation cut from Table~\ref{tab:traditional-energy-cuts}, and surviving counts are then aggregated into $5^\circ$ intervals over $0^\circ$--$50^\circ$. Relative $Q$-factor gains in the lower panels of Fig.~\ref{fig:differential} are defined as
\begin{equation}
  G=100\left(\frac{Q_{\rm DL}}{Q_{\rm trad}}-1\right)\%.
  \label{eq:app-relative-gain}
\end{equation}

\subsection{Bootstrap Intervals and Scaling Summaries}

Vertical uncertainty bars in Fig.~\ref{fig:differential} represent $95\%$ percentile confidence intervals computed from $30{,}000$ class-stratified paired bootstrap resamples of the test set with validation thresholds held fixed, thereby preserving event-by-event correlations across methods. In the label-scaling study (Fig.~\ref{fig:label-scaling}), $\max(\epsilon_\gamma P_\gamma)$ is obtained for each run by scanning distinct thresholds on the balanced test set to maximize $(g/N_\gamma)[g/(g+p)]$, where $g$ and $p$ denote surviving photon and proton counts out of $N_\gamma = 6\times 10^5$ test photons. Multi-seed configurations ($50$ seeds at $1$ event per class and $10$ seeds at $2$--$300$ events per class) are summarized by their sample mean and standard deviation.
\FloatBarrier

\balance
\section{Latent-Space Representation Analysis}
\label{app:representation}

Analysis of the frozen pretrained encoder in Section~\ref{sec:representation} uses three disjoint, class-balanced partitions: a $6\times 10^5$-event fitting sample used to compute the PCA basis (Eq.~\eqref{eq:pc-coordinate}), standardize physical summary observables (Eq.~\eqref{eq:proxy-standardization}), and fit the ordinary-least-squares orthogonalization coefficients in Eq.~\eqref{eq:physical-score-orthogonalization}; a validation partition used to select candidate PySR symbolic expressions along the complexity--accuracy Pareto frontier; and an independent $4\times 10^5$-event evaluation sample on which all held-out $R^2$ values in Table~\ref{tab:physical-proxy-pcs} are reported.

Writing $f_k$ for the explained-variance ratio of $\mathrm{PC}_k$ and $R_k^2$ for its held-out proxy coefficient of determination, the fraction of variance within the four-component PCA subspace captured by the symbolic surrogates is
\begin{equation}
  F_4=\frac{\sum_{k=1}^{4}f_k R_k^2}{\sum_{k=1}^{4}f_k} = 93.4\%.
  \label{eq:app-variance-closure}
\end{equation}
The scatter projections in Fig.~\ref{fig:physical-atlas} display a balanced random subsample of $6\times 10^4$ events drawn from the $4\times 10^5$-event held-out evaluation set.

\FloatBarrier

\end{document}